\pdfoutput=1
\documentclass[sigconf,natbib=true,nonacm=true]{acmart}

\renewcommand\footnotetextcopyrightpermission[1]{}
\usepackage{multirow}
\usepackage{enumitem}
\usepackage{microtype}
\usepackage{placeins}

\newcommand{\boolsplade}{\textsc{Bool-SPLADE}}
\newcommand{\ptrhead}{\textsc{PointerHead}}

\begin{document}

\title{\boolsplade: Expanding the Logical Expressivity of Learned Sparse Retrieval}

\author{Hua Chen}
\orcid{0009-0009-9972-5397}
\affiliation{%
  \institution{Ant Group}
  \city{Beijing}
  \country{China}
}
\email{xuanji.ch@antgroup.com}

\author{Ruoxuan Li}
\orcid{0009-0000-3229-2413}
\authornote{Work done during an internship at Ant Group.}
\affiliation{%
  \institution{East China Normal University}
  \city{Shanghai}
  \country{China}
}
\email{rxlee@stu.ecnu.edu.cn}

\begin{abstract}
Learned sparse retrievers score each document with a single dot product, leaving logical structure already stored in a frozen index unused.
When the only full match to $k{\ge}2$ requirements is the average of $k$ partial matches, its dot product equals their mean for every signed query vector, so a partial match always ties or beats it; scoring each requirement separately with a soft conjunction ranks it strictly first on the same fixed vectors.
Likewise, on $(A{\land}B){\lor}(C{\land}D)$, taking a max over branches separates valid matches from cross-matches that no single dot product can outrank, even with linear branch scores.
\boolsplade{} parses requirements, alternatives, and exclusions in one frozen encoder pass via marginal-edge-first decoding, expands parallel options into branches, retrieves candidates via one signed dot product per branch, and scores each requirement separately.
On \textsc{LIMIT+} across nine frozen backbones (66M--8B), structured execution of the same parse lifts all 9/9 backbones (mean nDCG@10 $0.434{\to}0.475$, vs.\ corpus-aligned flat \texttt{BIO} $0.434$), cuts top-1 negation violations $6.0\%{\to}1.0\%$, and boosts polarity pairs $+6.5$\,pp.
Fixed-parse isolations confirm both mechanisms: branch max beats linear sum on 9/9 backbones ($+0.101$), and soft-conjunction reranking lifts 8/9 on three-way conjunctions ($0.578{\to}0.651$, $+0.073$; $+0.005$ overall).
On 4-domain \textsc{X-BENCH} (1.17M docs), pure-neural parsing beats regex rules by $+7.92$\,pp (9/9) and corpus-aligned \texttt{BIO} by $+1.75$\,pp (8/9; 0.19\% \textsc{SciFact} FP), while matching or beating \texttt{BIO} across all 9 backbones on \textsc{ExcluIR-90K} ($.8238/.8476$ vs.\ $.8239/.8468$; 9/9 over regex).
\end{abstract}


\maketitle

% Standard two-column top figure (floats cleanly to the top of Page 2 in SIGIR layout).
\begin{figure*}[t]
\centering
\IfFileExists{figures/fig1_conjunction.pdf}{%
  \includegraphics[width=0.78\textwidth]{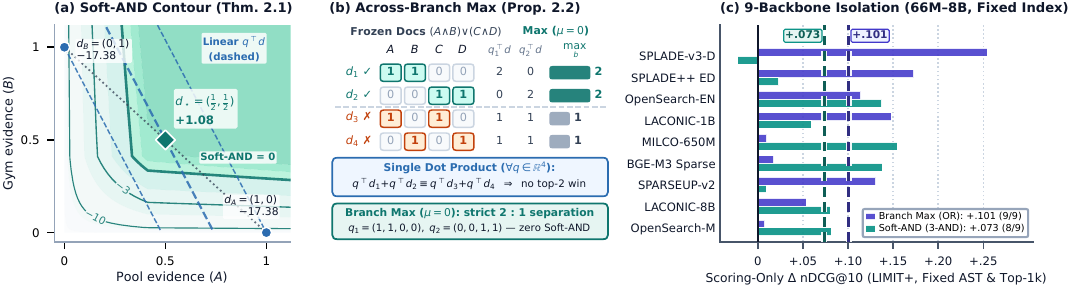}%
}{%
  \includegraphics[width=0.78\textwidth]{output/pdf/fig1_conjunction.pdf}%
}
\caption{\textbf{Frozen-index barriers \& 9-backbone validation.} \textbf{(a)} Linear iso-lines trap $d_\star{=}(\frac12,\frac12)$; Soft-AND isolates $d_\star$ (Thm.~\ref{thm:frozen-and}). \textbf{(b)} $\mu{=}0$ branch max separates $\{d_1,d_2\}$ $2{:}1$ (Prop.~\ref{prop:frozen-or}). \textbf{(c)} Fixed-AST \textsc{LIMIT+}: branch max lifts 9/9 ($+.101$), Soft-AND 8/9 ($+.073$).}
\Description{Three-panel figure showing a 2D Soft-AND contour plot isolating the midpoint, a 4-document matrix proving across-branch max separation at mu=0, and a horizontal grouped bar chart of scoring-only nDCG@10 gains across nine public frozen backbones on LIMIT+.}
\label{fig:frozen-and}
\end{figure*}

\section{Introduction}
\label{sec:intro}

A traveler needs a hotel with both a pool and a gym; a larger pool cannot compensate for a missing gym.
Can learned sparse retrieval (LSR) express this preference simply by choosing the right query vector?
In Figure~\ref{fig:frozen-and}a, two coordinates record pool and gym evidence: two partial hotels have vectors $(1,0)$ and $(0,1)$, while the only qualifying hotel has $(\tfrac12,\tfrac12)$.
The index already tells us which hotel qualifies, yet its vector is the midpoint of the other two: for \emph{every} query vector, its dot-product score is their mean, so a partial match always ties or beats it.
An encoder such as SPLADE can expand and reweight the query~\cite{formal2021splade,formal2022spladeplus}, but cannot move the midpoint.

\emph{A frozen sparse index can be more expressive than its scoring function.}
We make this precise by asking which documents a scorer can rank strictly first with all document vectors fixed.
Theorem~\ref{thm:frozen-and} extends the midpoint obstruction to any $k\geq 2$ requirements and shows how a soft conjunction recovers the ranking on the same candidates; Proposition~\ref{prop:frozen-or} adds an independent obstruction for $(A\land B)\lor(C\land D)$ resolved by taking a max over branches even with linear branch scores (Figure~\ref{fig:frozen-and}b).

Recent work asks how many dimensions or vectors retrieval needs~\cite{weller2025limit,agarwal2026andor}, while logical/exclusionary retrievers rely on fine-tuned encoders~\cite{weller2024promptriever,shen2025logicol} or multi-vector indexes~\cite{khattab2020colbert,ali2026excise}.
Keeping the document index fixed, we revisit extended Boolean retrieval~\cite{salton1983extended}: grading each condition separately before combining evidence.

In \boolsplade{}\footnote{Code, verified blind benchmarks, and pretrained checkpoints will be released publicly.}, a lightweight parser reads the frozen encoder's hidden states in the same pass, compiles requirements, alternatives, and exclusions into a Boolean tree, and executes two-stage scoring over the unchanged index (walked through end-to-end in Figure~\ref{fig:arch}b).
Executing the \emph{exact same} parse on \textsc{LIMIT+}~\cite{degenhart2026limitplus} as structured slots vs.\ a flat signed vector lifts \emph{all 9/9} frozen backbones (66M--8B; $+0.041$ nDCG@10, \texttt{NV@1} $6.0\%{\to}1.0\%$, polarity pairs $+6.5$\,pp).
Scoring-only isolations (Figure~\ref{fig:frozen-and}c) confirm both mechanisms directly: branch max lifts 9/9 backbones ($+0.101$), and soft-conjunction reranking improves 8/9 on three-way conjunctions ($+0.073$) with every document vector fixed.

\section{Methodology}
\label{sec:method}

Given any frozen LSR backbone, \boolsplade{} leaves all indexed document vectors $d\in\mathbb{R}_{\ge 0}^{|\mathcal{V}|}$ untouched.
One forward pass over the query outputs token sparse activations $Z\in\mathbb{R}_{\ge 0}^{L\times|\mathcal{V}|}$ and all-layer hidden states $H\in\mathbb{R}^{K\times L\times D}$, feeding a single unified query-side parser (1.27M--1.91M parameters) across every benchmark.

\subsection{Single-Pass Query Parsing}
\label{sec:ptr}

\begin{figure*}[t]
\centering
\includegraphics[width=0.65\textwidth]{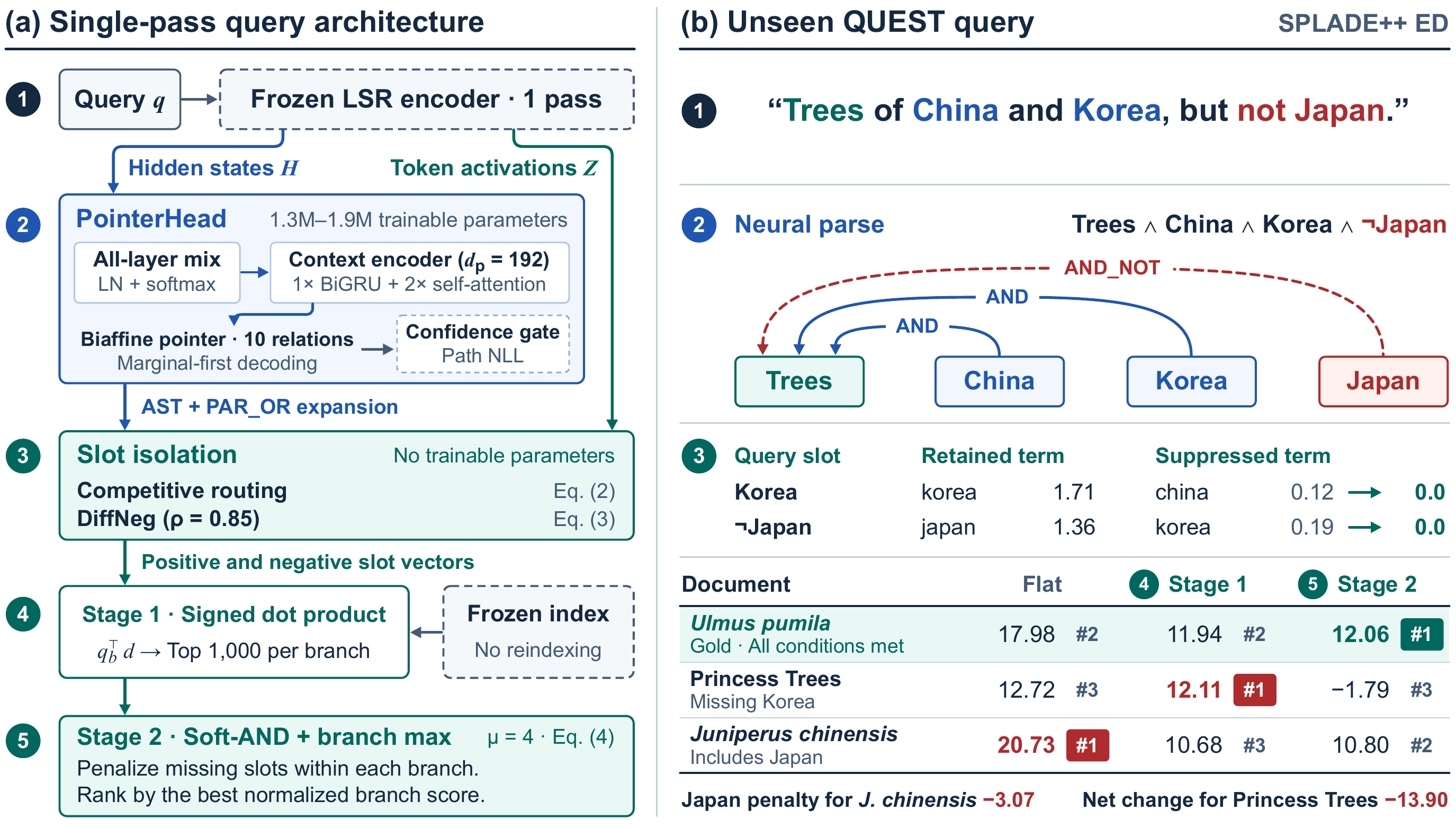}
\caption{\textbf{\boolsplade{} architecture and \textsc{SPLADE++ ED} walkthrough.} \textbf{(a)}~\ptrhead{} reads frozen layers $H$ in one pass to compile an AST, isolate slots from $Z$, and score frozen indexes. \textbf{(b)}~Unseen \textsc{QUEST} query: routing/\texttt{DiffNeg} clear leakage, Stage~1 demotes \emph{Juniperus}, Stage~2 ranks \emph{Ulmus pumila} \#1.}
\label{fig:arch}
\end{figure*}

Instead of calling a second LLM to rewrite the query, \ptrhead{} extracts Boolean structure directly from the frozen encoder's hidden states in the same pass.
Each query compiles into a compact Boolean tree (DNF of CNF): alternative branches $\bigvee_{b=1}^{B}\mathcal{B}_b$, mandatory slots $\mathcal{M}_b$, exclusions $\mathcal{N}_b$, and optional modifiers $\mathcal{O}_b$, distinguishing synonyms (\texttt{SYN\_OR}) from parallel options (\texttt{PAR\_OR}).
As shown in Figure~\ref{fig:arch}, \ptrhead{} fuses all frozen layers via per-layer LayerNorm and sharp softmax ($\tau_{\mathrm{mix}}{=}0.25$) into $\bar{h}\in\mathbb{R}^{L\times D}$, then applies a \textbf{micro context encoder} ($d_p{=}192$): a linear projection, a residual 1L BiGRU (local spans and negation scope), and residual 2L self-attention (4 heads, long-range \texttt{OR}/branch scope) yielding $x\in\mathbb{R}^{L\times 192}$.
Prepending learned \texttt{[DROP]} and \texttt{[ROOT]} targets gives $L{+}2$ parent candidates for \textbf{biaffine pointer and edge scorers}~\cite{dozat2017biaffine}, $s(i,j){=}u_i^\top W v_j + b_{\mathrm{dist}}(j{-}i)$, jointly predicting parent arcs, 10 edge types (\texttt{BRANCH}, \texttt{AND}, \texttt{AND\_NOT}, \texttt{PAR\_OR}, \texttt{SYN\_OR}, \texttt{CONT}, \texttt{SHOULD}, \texttt{GLOBAL\_*}, \texttt{DROP}), and slot weights.
Unlike flat taggers, pairwise arcs attach slots and exclusions to their branch; adjacent \texttt{CONT} ($i{\to}i{-}1$) guarantees deterministic compilation and exact token grounding $I_e\subseteq\{1..L\}$.
Because greedy joint $\arg\max_{p,e}P(p,e)$ dilutes edge mass across multiple candidate parents, we decode in $O(L)$ via \textbf{Marginal-Edge-First} selection, $e_i^*{=}\arg\max_e\sum_p P(p,e)$ followed by $p_i^*{=}\arg\max_p P(p,e_i^*)$ (preventing \texttt{CONT} from attaching to \texttt{[DROP]} tokens; App.~\ref{app:decoding}), while mean path NLL ($-\tfrac{1}{L}\sum_i(\log p_{\mathrm{arc}}{+}\log p_{\mathrm{rel}})$) provides a free confidence gate (\S\ref{sec:analysis}).

\paragraph{Risk-Aligned Training \& Verified Corpus}
Because dropped tokens cover ${\sim}40\%$ of queries while exclusions are under $2\%$, plain cross-entropy misses negations (\S\ref{sec:exp_ablation}).
We train \ptrhead{} (AdamW, LR $1.5{\times}10^{-3}$, $5\times$ mix LR, EMA $0.992$, 22 epochs, $\mathrm{max\_len}{=}320$) with:
\begin{equation}
\mathcal{L}_{\mathrm{ptr}}\!=\!\mathcal{L}_{\mathrm{arc}}^{(w_{\mathrm{tok}})}\!+\!\mathcal{L}_{\mathrm{rel}}^{(w_{\mathrm{edge}})}\!+\!0.5\mathcal{L}_{\mathrm{surv}}\!+\!0.25(\mathcal{L}_{\mathrm{miss}}\!+\!\mathcal{L}_{\mathrm{false}}\!+\!\mathcal{L}_{\mathrm{br}}),
\label{eq:risk_loss}
\end{equation}
where $w_{\mathrm{tok}}$ downweights \texttt{DROP} ($0.5$), $w_{\mathrm{edge}}$ boosts \texttt{AND\_NOT} ($2.0$; \texttt{BRANCH} $1.0$), $\mathcal{L}_{\mathrm{surv}}$ penalizes dropping mandatory/excluded spans, $\mathcal{L}_{\mathrm{miss}}$ and $\mathcal{L}_{\mathrm{false}}$ balance missed vs.\ false negations ($1{:}1$), and $\mathcal{L}_{\mathrm{br}}$ suppresses spurious branch splits ($0/6{,}300$ ghost branches).
Both \ptrhead{} and the matched-capacity \texttt{BIO} baseline train on the \emph{exact same} 25,896 verified bilingual trees (12,153 ZH + 13,743 EN; 13,743 EN for English-only backbones; verified by open-weights \texttt{GLM-5.1}$\times$\texttt{Qwen3.6} with zero exact/6-gram eval overlap).
Checkpoints are selected on a 5\% internal split; all main runs use pure-neural decoding without lexical fallbacks.

\begin{table*}[t]
\centering
\caption{\textbf{Zero-Shot \textsc{LIMIT+} (700q) \& 200 Polarity Pairs (Frozen Indexes, Pure-Neural, Seed 42).} \texttt{BIO-Flat}/\ptrhead{} share the 25,896 corpus. \texttt{Ptr-Flat}: 1 vector; \texttt{+Struct} ($\mu{=}0$): slots/branches; \texttt{+Soft-AND} ($\mu{=}4$): reranks Top-1k. \texttt{NV@1}: top-1 violations; \texttt{Pairs}: both-side Hit@1.}
\label{tab:main_compositional}
\footnotesize
\renewcommand{\arraystretch}{0.74}
\setlength{\tabcolsep}{3.2pt}
\begin{tabular*}{\textwidth}{@{\extracolsep{\fill}}lccccccc@{}}
\toprule
& \multicolumn{4}{c}{\textbf{All 700 Queries nDCG@10 ($\uparrow$)}} & \textbf{3-AND Subset ($\uparrow$)} & \textbf{NV@1 ($\downarrow$)} & \textbf{200 Pairs ($\uparrow$)} \\
\cmidrule(lr){2-5}\cmidrule(lr){6-6}\cmidrule(lr){7-7}\cmidrule(lr){8-8}
\textbf{Frozen Public Backbone (Family, Scale)} & \textbf{\texttt{BIO-Flat}} & \textbf{\texttt{Ptr-Flat}} & \textbf{\texttt{+Struct} ($\mu{=}0$)} & \textbf{\texttt{+Soft-AND} ($\mu{=}4$)} & \textbf{100q, $\mu{=}0{\to}4$} & \textbf{\texttt{PF}$\to$\texttt{Full}} & \textbf{\texttt{PF}$\to$\texttt{Full}} \\
\midrule
\textsc{SPLADE-v3-Distil} (DistilBERT, 66M) & .565 & .564 & \textbf{.633} & .625 & \textbf{.764}$\to$.742 & 0.5$\to$\textbf{0.0\%} & 44.5$\to$\textbf{50.5\%} \\
\textsc{OpenSearch-v2-EN} (DistilBERT, 66M) & .358 & .358 & .406 & \textbf{.435} & .496$\to$\textbf{.633} & \textbf{1.5}$\to$\textbf{1.5\%} & 21.0$\to$\textbf{28.5\%} \\
\textsc{SPLADE++ ED} (BERT, 110M) & .537 & .534 & \textbf{.569} & .567 & .704$\to$\textbf{.727} & \textbf{2.5}$\to$\textbf{2.5\%} & 43.5$\to$\textbf{45.0\%} \\
\textsc{OpenSearch-Multi} (mBERT, 178M) & .065 & .065 & .070 & \textbf{.102} & .048$\to$\textbf{.129} & \textbf{1.5}$\to$2.0\% & 0.5$\to$\textbf{4.0\%} \\
\textsc{SPARSEUP-v2} (ModernBERT, 149M) & .516 & .515 & \textbf{.544} & .539 & .755$\to$\textbf{.764} & \textbf{0.0}$\to$\textbf{0.0\%} & \textbf{44.0}$\to$\textbf{44.0\%} \\
\textsc{BGE-M3 Sparse} (XLM-R, 568M) & .424 & .426 & .428 & \textbf{.433} & .510$\to$\textbf{.648} & 0.5$\to$\textbf{0.0\%} & 29.5$\to$\textbf{33.0\%} \\
\textsc{MILCO-650M} (EuroBERT, 650M) & .494 & .496 & \textbf{.521} & .504 & .658$\to$\textbf{.812} & \textbf{0.0}$\to$\textbf{0.0\%} & 40.0$\to$\textbf{46.5\%} \\
\textsc{LACONIC-1B} (Llama-3.2, 1B) & .469 & .469 & .533 & \textbf{.536} & .675$\to$\textbf{.734} & \textbf{0.5}$\to$\textbf{0.5\%} & 43.5$\to$\textbf{47.0\%} \\
\textsc{LACONIC-8B} (Llama-3.1, 8B) & .477 & .478 & .529 & \textbf{.535} & .591$\to$\textbf{.672} & 47.0$\to$\textbf{2.5\%} & 21.0$\to$\textbf{47.5\%} \\
\midrule
\textbf{9-Backbone Mean (Seed 42)} & .434 & .434 & .470 & \textbf{.475} & .578$\to$\textbf{.651} & 6.0$\to$\textbf{1.0\%} & 31.9$\to$\textbf{38.4\%} \\
\textbf{3 Core $\times$ 3 Seeds (9 Runs)} & .477 & .476 & .511 & \textbf{.514} & .635$\to$\textbf{.712} & 1.2$\to$\textbf{1.0\%} & 38.8$\to$\textbf{41.7\%} \\
\textit{Known-Template Reference (9-bb)} & \textit{--} & \textit{.434} & \textit{.491} & \textit{\textbf{.512}} & \textit{.610$\to$\textbf{.696}} & \textit{--} & \textit{36.9$\to$\textbf{40.4\%}} \\
\bottomrule
\end{tabular*}
\vspace{1pt}\par\noindent\parbox{\textwidth}{\scriptsize 95\% CIs (10k boot., 0/6,300 ghosts): \texttt{+Soft-AND} beats \texttt{Ptr-Flat} $+0.0414$ [$+0.0356,+0.0471$] (\textbf{9/9}; \texttt{ep22}: $.475$) and \texttt{BIO-Flat} $+0.0412$ [$+0.0353,+0.0468$] (\textbf{9/9}); Soft-AND ($\mu{=}4{-}0$) $+0.0047$ [$+0.0003,+0.0091$] (5/9; peak $\mu{\in}[1,2]$: $.4754$), \texttt{2-AND} $+0.0138$ (7/9), \texttt{3-AND} $+0.0734$ [$+0.0613,+0.0851$] (8/9), \texttt{A$\wedge$B$\wedge\neg$C} $+0.0181$; \texttt{Pairs} $+6.50$\,pp (vs.\ \texttt{BIO} $+6.72$). 3$\times$3 wins \textbf{9/9} vs.\ \texttt{PF} ($+0.0375$) \& \texttt{BIO} ($+0.0370$).}
\end{table*}

\subsection{Slot Vector Isolation \& Two-Stage Execution}
\label{sec:routing}

In a contextual sparse encoder, term expansion smears evidence across clauses (e.g., in Figure~\ref{fig:arch}b, \texttt{china} leaks into \texttt{[Korea]} at $0.12$ and \texttt{korea} leaks into $\neg$\texttt{[Japan]} at $0.19$).
To keep conditions separated without modifying the backbone, each positive span forms $V_e = \max_{t\in I_e}Z_t$ and applies zero-parameter \textbf{Competitive Routing} (masked softmax per term $v$ over active spans $V_{e,v}{>}\delta$, $\delta{=}10^{-6}$, $\tau_{\mathrm{cr}}{=}0.35$; $\gamma_{e,v}{=}0$ if none active), assigning shared terms mainly to their strongest slot ($-92.8\%$ cross-slot cosine leakage on \textsc{SPLADE++}, zeroing leaked \texttt{china} in \texttt{[Korea]}):
\begin{equation}
\gamma_{e,v} = \frac{\mathbb{I}[V_{e,v}{>}\delta]\exp(V_{e,v}/\tau_{\mathrm{cr}})}{\sum_{e'=1}^{E}\mathbb{I}[V_{e',v}{>}\delta]\exp(V_{e',v}/\tau_{\mathrm{cr}})},\quad
\tilde{V}_{e,v} = \gamma_{e,v} V_{e,v}.
\label{eq:comp_routing}
\end{equation}
In branch $b$, slot $j\in\mathcal{M}_b$ forms $u_{b,j} = \mathrm{prune}_{128}(\max_{e\in\mathrm{slot}_j}\tilde{V}_e)$ with positive envelope $V_{\mathrm{pos}}^{(b)} = \max_{j}\max_{e\in\mathrm{slot}_j}\tilde{V}_e$.
Because subtracting a raw excluded span erases shared topic words (e.g., \texttt{korea} inside $\neg$\texttt{[Japan]}), zero-parameter \textbf{Differential Negation} (\texttt{DiffNeg}, $\rho{=}0.85$) subtracts only terms unique to the excluded clause:
\begin{equation}
v_{b,n}^- = \mathrm{prune}_{64}\!\Big(\mathrm{ReLU}\!\big(\max_{e\in n}V_e - \rho\, V_{\mathrm{pos}}^{(b)}\big)\Big).
\label{eq:diff_neg}
\end{equation}

\paragraph{Two-Stage Execution \& Expressivity}
We expand parallel options (\texttt{PAR\_OR}) via Boolean distributivity, $A\land(B\lor C)=(A\land B)\lor(A\land C)$ (capped at 8 branches; \texttt{SYN\_OR} stays pooled in one slot), and omit $\mathcal{O}_b$ on \textsc{LIMIT+}.
\textbf{Stage~1:} Branch $b$ runs one signed dot product $q_b{=}\sum_{j=1}^{|\mathcal{M}_b|} u_{b,j} - \alpha_{\mathrm{neg}}\sum_{n\in\mathcal{N}_b} v_{b,n}^-$ ($\alpha_{\mathrm{neg}}{=}1$) over the frozen index for Top-$M{=}1{,}000$ candidates $\mathcal{C}_b$ (linear/two-pass where pruning assumes nonnegative weights).
\textbf{Stage~2:} Single-slot branches keep $S_b(d){=}q_b^\top d$. For $|\mathcal{M}_b|\ge 2$ and $d\in\mathcal{C}_b$, let $s_{b,j}(d){=}\max(u_{b,j}^\top d,0)$ with candidate-local cap $c_{b,j}{=}\max(0.55\cdot\mathrm{median}(\text{top-}20\text{ pos.\ } s_{b,j}), 10^{-4})$ (else $1.0$):
\begin{equation}
S_b(d) = q_b^\top d + \mu\sum_{j=1}^{|\mathcal{M}_b|}\log\!\Big(\epsilon + \min\!\Big\{\frac{s_{b,j}(d)}{c_{b,j}},\,1\Big\}\Big),
\label{eq:unified_sindi}
\end{equation}
with natural $\log$, $\mu{=}4$, $\epsilon{=}0.01$: matching every slot adds near-zero adjustment, while missing a slot incurs a large penalty (Figure~\ref{fig:arch}b).
For $B{\ge}2$, each branch is divided by $\max_{d\in\mathcal{C}_b} S_b(d)$ if $>10^{-6}$ (else $1.0$), taking $S_{\mathrm{DNF}}(d)=\max_{b}\hat{S}_b(d)$ over branches retrieving $d$.
Because candidate-local scaling adapts across backbones, all five scoring constants ($\tau_{\mathrm{cr}},\rho,0.55,\mu,\epsilon$) stay fixed globally on wide sensitivity plateaus (App.~\ref{app:plateau}).
Because \texttt{OR} dispatches per branch and \texttt{AND\_NOT}/\texttt{SHOULD} act via Stage-1 weights, truncation affects only multi-slot \texttt{AND} (controllable via $M$ or per-slot union).

% Body insert. The ACM sigconf class provides theorem and proof.
\begin{theorem}[Conjunction on a frozen index]\label{thm:frozen-and}
For every $k\ge 2$, there are $k+1$ fixed nonnegative document
vectors and $k$ required slots such that no single dot product,
even with signed query weights, ranks the only document matching
all slots strictly first. Soft-AND does so on the same candidates
for any shared cap $c>0$ and $\mu,\epsilon>0$.
\end{theorem}

\begin{proof}
Use one branch with singleton slots $e_1,\ldots,e_k$, the standard
basis of $\mathbb{R}^k$. Take $d_i=e_i$ and
$d_\star=\frac1k\sum_i d_i$. A slot matches if its dot product is
positive. Only $d_\star$ matches every slot. For any $q\in\mathbb{R}^k$,
\[
 q^\top d_\star=\tfrac1k\textstyle\sum_i q^\top d_i
 \le \max_i q^\top d_i .
\]
Keep all $k+1$ candidates. The linear term is $1$ for each document.
For a document $x$, Soft-AND adds
$\mu\sum_j\log(\epsilon+\min\{x_j/c,1\})$ (natural $\log$) to this term; symmetric calibration in Eq.~\eqref{eq:unified_sindi} yields a common cap $c>0$.
Write $u=\min\{1/c,1\}>0$. Since $\min\{1/(kc),1\}\ge u/k$,
strict concavity of $\log$ gives, for every $i$,
\[
\begin{aligned}
 (S(d_\star)-S(d_i))/\mu
 &\ge k\log(\epsilon+u/k)\\
 &\quad-\log(\epsilon+u)-(k-1)\log\epsilon>0 .\qedhere
\end{aligned}
\]
\end{proof}

\begin{proposition}[Disjunctive branch max at $\mu=0$]\label{prop:frozen-or}
For $(A\land B)\lor(C\land D)$ over $\mathbb{R}^4$, take matching documents $d_1=(1,1,0,0)$ and $d_2=(0,0,1,1)$, and non-matching cross-matches $d_3=(1,0,1,0)$ and $d_4=(0,1,0,1)$.
For every $q\in\mathbb{R}^4$, $q^\top d_1 + q^\top d_2 = q^\top d_3 + q^\top d_4$, so no single dot product satisfies $\min\{q^\top d_1,q^\top d_2\}>\max\{q^\top d_3,q^\top d_4\}$.
With branches $q_1=(1,1,0,0)$ and $q_2=(0,0,1,1)$ at $\mu=0$, $\max_b q_b^\top d$ scores $2$ on $\{d_1,d_2\}$ vs.\ $1$ on $\{d_3,d_4\}$ (equal branch peaks of $2$ preserve the strict $2{:}1$ separation under peak normalization).
\end{proposition}

Both proofs isolate scoring expressivity with exact slots and candidate inclusion; setting $\mu{=}0$ reduces Eq.~\eqref{eq:unified_sindi} to linear $q_b^\top d$ while keeping $\max_b$ (\S\ref{sec:exp_main}).

\section{Experiments}
\label{sec:exp}

We evaluate nine public frozen LSR backbones (66M--8B, six families; Table~\ref{tab:main_compositional})~\cite{lassance2024spladev3,formal2022spladeplus,chen2024bgem3,nguyen2025milco,xu2026laconic}.
Every run keeps document vectors fixed, uses one query-encoder pass, and runs pure-neural decoding without lexical keyword fallbacks; paired 95\% CIs use 10,000 query-level bootstrap resamples (seed 2027).

\begin{table*}[t]
\centering
\caption{\textbf{Single-Pass Exclusion \& Safety (Pure-Neural, Frozen Indexes).} \textbf{Left:} \textsc{X-BENCH}~\cite{ali2026excise} \texttt{Success@10} (\%) on 4 OOD domains (1,098q$\times$1.17M, $\alpha_{\mathrm{neg}}{=}0.5$) by explicit (\texttt{T1}), implicit (\texttt{T2}), compound (\texttt{T3}) exclusions, plus \textsc{SciFact}~\cite{wadden2020scifact} (300q) and verified \texttt{NoNot} (2,183 EN / 3,333 bi.) false triggers. \textbf{Right:} \textsc{ExcluIR-90K}~\cite{zhang2025excluir} (3,452q, 9 runs; $\alpha_{\mathrm{neg}}{=}0$: mask-only). \texttt{BIO}/\texttt{Ptr} share the 25,896 corpus.}
\label{tab:exclusion_main}
\renewcommand{\arraystretch}{0.72}
\setlength{\tabcolsep}{2.8pt}
\resizebox{\textwidth}{!}{
\begin{tabular}{l c c c c c c @{\hspace{8pt}} l c c c c}
\toprule
\textbf{\textsc{X-BENCH} (1,098q, 9-bb / 3$\times$3)} & \textbf{All ($\uparrow$)} & \textbf{T1 Expl.} & \textbf{T2 Impl.} & \textbf{T3 Comp.} & \textbf{SciF ($\downarrow$)} & \textbf{NoNot ($\downarrow$)} & \textbf{\textsc{ExcluIR-90K} (9 Runs)} & \textbf{$\alpha_{\mathrm{neg}}$} & \textbf{MRR@10 ($\uparrow$)} & \textbf{R@10 ($\uparrow$)} & \textbf{NV@1 ($\downarrow$)} \\
\cmidrule(lr){1-7}\cmidrule(lr){8-12}
\textsc{BM25} Flat / \textsc{BM25}+Rule & 19.85 / 38.53 & 21.58 / \textbf{61.63} & 25.67 / 25.67 & 12.14 / 23.12 & 0.00 / 7.00 & 0.00 / 8.61 & \texttt{Flat} (no negation) & -- & 0.7511 & \textbf{95.15\%} & 38.82\% \\
\cmidrule(lr){1-7}\cmidrule(lr){8-12}
\texttt{Flat} (9-bb mean) & 23.95 & 26.49 & 26.14 & 18.79 & 0.00 & 0.00 & \texttt{1P-Rule} (regex span) & 0.5 & 0.8055 & 90.65\% & 11.49\% \\
\texttt{1P-Rule} (regex span, 9-bb) & 38.49 & 58.43 & 26.14 & 26.43 & 7.00 & 6.96 & \texttt{BIO} (pure neural) & 0.5 & \textbf{0.8324} & \textbf{91.63\%} & \textbf{6.94\%} \\
\texttt{BIO} (pure neural, 9-bb) & 44.67 & 59.37 & 30.75 & 40.43 & 0.41 & 2.33 & \textbf{\texttt{Ptr} (pure neural)} & 0.5 & 0.8292 & \textbf{91.63\%} & 7.59\% \\
\textbf{\texttt{Ptr} (pure neural, 9-bb)} & \textbf{46.42} & \textbf{59.58} & \textbf{33.10} & \textbf{43.45} & \textbf{0.19} & \textbf{1.80} & \textit{\texttt{Rule+Ptr} (hybrid)} & 0.5 & \textit{0.8167} & \textit{89.82\%} & \textit{6.40\%} \\
\cmidrule(lr){8-12}
\textit{\texttt{Rule+Ptr} (9-bb hybrid)} & \textit{44.57} & \textit{58.41} & \textit{33.10} & \textit{38.99} & \textit{$\ge$7.00} & \textit{$\ge$6.96} & \texttt{1P-Rule} (regex span) & 0.0 & 0.8362 & 93.08\% & 13.72\% \\
\cmidrule(lr){1-7}
\texttt{1P-Rule} (3 Core $\times$ 3 Seeds) & 39.74 & 60.51 & 25.07 & 28.90 & 7.00 & 6.63 & \texttt{BIO} (pure neural) & 0.0 & \textbf{0.8620} & \textbf{93.98\%} & \textbf{9.86\%} \\
\texttt{BIO} (pure neural, 9 runs) & 47.27 & \textbf{61.66} & 31.41 & 45.28 & 0.44 & 2.17 & \textbf{\texttt{Ptr} (pure neural)} & 0.0 & 0.8595 & \textbf{93.98\%} & 10.34\% \\
\textbf{\texttt{Ptr} (pure neural, 9 runs)} & \textbf{48.30} & 61.63 & \textbf{32.24} & \textbf{47.78} & \textbf{0.11} & \textbf{1.60} & \textit{\texttt{Rule+Ptr} (hybrid)} & 0.0 & \textit{0.8533} & \textit{92.71\%} & \textit{9.19\%} \\
\textit{\texttt{Rule+Ptr} (9 runs hybrid)} & \textit{46.27} & \textit{60.51} & \textit{32.24} & \textit{42.68} & \textit{$\ge$7.00} & \textit{7.46} & \texttt{Ptr$-$Rule} (732 miss) & 0.0 & \textbf{+0.0804} & $-1.77$\,pp & \textbf{$-$21.38\,pp} \\
\bottomrule
\end{tabular}}
\vspace{1pt}\par\noindent\parbox{\textwidth}{\scriptsize All 9 backbones cover all 4 \textsc{X-BENCH} domains (1,098q) \& full \textsc{ExcluIR-90K} (3,452q). \textsc{X-BENCH} 9-bb: \texttt{Ptr} beats \texttt{Rule} \textbf{9/9} ($+7.92$ [$+6.65,+9.24$]\,pp), \texttt{Rule+Ptr} \textbf{9/9} ($+1.85$), \texttt{BIO} \textbf{8/9} ($+1.75$ [$+1.22,+2.29$]; $2.2\times$ fewer \textsc{SciFact} FP, $0\%$ on 7/9; 3$\times$3 $+1.03$). \textsc{ExcluIR} 9-bb (\texttt{s42}): \texttt{Ptr} \textbf{.8238/.8476} vs.\ \texttt{BIO} $.8239/.8468$ (6/9 at $\alpha{=}0$, \texttt{NV@1} $8.44/11.66\%$ vs.\ $8.53/11.87\%$; \textbf{9/9} vs.\ \texttt{Rule} at $\alpha{=}.5$).}
\end{table*}

\subsection{Structured Execution \& Scoring Isolation}
\label{sec:exp_main}

On \textsc{LIMIT+}~\cite{degenhart2026limitplus} (700q, 50K frozen docs), Table~\ref{tab:main_compositional} runs the \emph{exact same} predicted parse as one flat signed vector (\texttt{Ptr-Flat}) vs.\ structured slots (\texttt{+Struct}, \texttt{+Soft-AND}).
Structured execution lifts \textbf{all 9/9 backbones}, raising nDCG@10 from $0.434$ to \textbf{$0.475$} ($+0.0414$, CI $[+0.0356,+0.0471]$; \texttt{ep22} $0.475$) and cutting \texttt{NV@1} from $6.0\%$ to \textbf{$1.0\%$} ($0.0\%$ on four backbones).
On 200 polarity pairs (flipping ``and $B$'' to ``but not $B$''), both-side Hit@1 rises $31.9\%{\to}\mathbf{38.4\%}$ ($+6.50$\,pp; 3$\times$3 $38.8\%{\to}\mathbf{41.7\%}$, \textbf{9/9}).
Single-slot queries also gain $+0.0377$ from \texttt{[DROP]} scaffolding removal, motivating our fixed-AST isolations.
Trained on the exact same verified corpus, \texttt{BIO-Flat} matches \texttt{Ptr-Flat} ($0.434$ vs.\ $0.434$, n.s.) at the single-vector ceiling, whereas tree execution beats \texttt{BIO-Flat} on \textbf{9/9} backbones ($+0.0412$, CI $[+0.0353,+0.0468]$) and \textbf{9/9} 3$\times$3 runs ($+0.0370$).

To separate scoring from pooling, \texttt{[DROP]} hygiene, and candidate selection, we run \textbf{two scoring-only isolations} fixing the tree, slot vectors, and candidate pool (Figure~\ref{fig:frozen-and}c):
\begin{itemize}[leftmargin=9pt,itemsep=0.2pt,topsep=1pt]
\item \textbf{Branch Max vs.\ Sum ($\mu{=}0$):} On \textsc{LIMIT+}'s 200 disjunctions (\texttt{A$\vee$B}, \texttt{A$\vee$B$\vee$C}), peak-normalized branch max beats sum on \textbf{9/9 backbones} by \textbf{$+0.1009$} ($0.172{\to}0.273$; raw $\mu{=}0$: $+0.0504$, 9/9), recovering 89\% of an oracle template's $+0.1130$.
\item \textbf{Soft-AND ($\mu{=}0{\to}4$):} Reranking identical Top-1,000 candidates leaves singles flat ($-0.0011$) while boosting conjunctions: \texttt{2-AND} $+0.0138$ (7/9), \texttt{3-AND} \textbf{$+0.0734$} (8/9; $43\%$--$77\%$ unsaturated candidates), \texttt{A$\wedge$B$\wedge\neg$C} $+0.0181$ (7/9), and polarity pairs $+2.56$\,pp; $\mu{\in}[1,2]$ peaks overall ($0.4754$) because $\mu{=}4$ penalizes noisy disjunctions ($-0.026$ to $-0.048$). Oracle templates reach $0.434{\to}0.491{\to}\mathbf{0.512}$ (\texttt{3-AND} $+0.0867$, 9/9).
\end{itemize}

\subsection{Single-Pass Exclusion}
\label{sec:exp_exclusion}

Table~\ref{tab:exclusion_main} evaluates single-pass exclusion with flat \texttt{DiffNeg} ($\rho{=}0.85$); \texttt{1P-Rule} matches 16 prefix/suffix cues (e.g., \emph{except, without, but not}) into the same \texttt{DiffNeg} scorer, and \texttt{Rule+Ptr} invokes \texttt{Ptr} only on regex misses:
\begin{itemize}[leftmargin=9pt,itemsep=0.2pt,topsep=1pt]
\item \textbf{\textsc{X-BENCH}~\cite{ali2026excise} (4 OOD domains, 1.17M docs):} Regex handles explicit cues (\texttt{T1}) yet collapses on implicit (\texttt{T2}) and compound exclusions (\texttt{T3}), falsely firing on 7\% of \textsc{SciFact}. Pure-neural \texttt{Ptr} beats \texttt{1P-Rule} on \textbf{9/9} backbones (\textbf{$+7.92$\,pp}; $+17.02$\,pp on \texttt{T3}) and \texttt{Rule+Ptr} (\textbf{9/9}). It also beats aligned \texttt{BIO} on \textbf{8/9} backbones ($+1.75$\,pp; 3$\times$3 $+1.03$\,pp) with $2.2\times$--$4.0\times$ fewer \textsc{SciFact} FP (\textbf{0.11\%--0.19\%}; $0\%$ on 7/9).
\item \textbf{\textsc{ExcluIR-90K}~\cite{zhang2025excluir} (3,452q, 9-bb \& 3$\times$3):} Pure-neural \texttt{Ptr} beats \texttt{1P-Rule} and \texttt{Rule+Ptr} on \textbf{9/9} 3$\times$3 runs (and \textbf{9/9} backbones at $\alpha{=}0.5$), cutting \texttt{NV@1} by $3.9$\,pp. On the 732 regex-missed queries, \texttt{Ptr} adds \textbf{$+0.0804$} MRR@10 and drops \texttt{NV@1} by \textbf{$21.4$\,pp}. Across all 9 backbones it beats 3-class \texttt{BIO} at $\alpha{=}0$ ($.8476$ vs.\ $.8468$, 6/9) and ties at $\alpha{=}0.5$ ($.8238$ vs.\ $.8239$, lower \texttt{NV@1}) while unlocking compositional search.
\end{itemize}

\subsection{Polarity Loss Ablation (2$\times$2)}
\label{sec:exp_ablation}

In a 36-run 2$\times$2 ablation on our 20K corpus (3$\times$3, guardrails on), toggling $(\mathcal{L}_{\mathrm{miss}},\mathcal{L}_{\mathrm{false}})$ leaves exact-tree accuracy flat ($69.1\%$--$69.5\%$) yet reshapes retrieval: \texttt{0/0} leaves \texttt{NV@1} at $20.9\%$ ($0.489$); \texttt{0/1} suppresses exclusions ($25.4\%$, $0.478$); \texttt{1/0} restores them ($10.0\%$, $0.494$); \textbf{\texttt{1/1}} wins (\textbf{$0.501$} nDCG, \textbf{$9.5\%$} \texttt{NV@1}, \textbf{$40.5\%$} Pairs; super-additive 8/9).

\section{Analysis, Latency, \& Limitations}
\label{sec:analysis}

\begin{figure}[t]
\centering
\includegraphics[width=0.76\columnwidth]{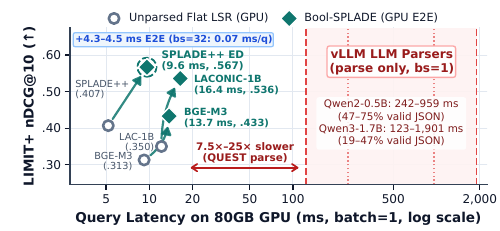}
\caption{\textbf{Latency--accuracy (80GB GPU, \texttt{bs=1}).} On the same GPU CSR index, \boolsplade{} adds $+0.12$--$0.19$ nDCG@10 at $+4.3$--$4.5$\,ms (\texttt{bs=32} $0.07$\,ms/q), $7.5\times$--$25\times$ faster than \texttt{vLLM}.}
\label{fig:pareto}
\end{figure}

\paragraph{Efficiency--Effectiveness Trade-Off}
Figure~\ref{fig:pareto} plots \texttt{bs=1} latency (700q, 50K GPU CSR index, PyTorch GPU routing/S2) vs.\ \textsc{LIMIT+} nDCG@10: \boolsplade{} adds \textbf{4.3--4.5\,ms} p50 over flat LSR (\textsc{SPLADE++} \textbf{9.6\,ms}, \textsc{BGE-M3} \textbf{13.7\,ms}, \textsc{LACONIC-1B} \textbf{16.4\,ms}; \texttt{bs=32} \textbf{0.07\,ms/q}), $7.5\times$--$25\times$ faster than \texttt{vLLM} ($123$--$242$\,ms \textsc{QUEST}, $1{,}901$\,ms \textsc{ANDOR}; $19\%$--$75\%$ valid JSON, App.~\ref{app:latency}).

\paragraph{Parse Quality \& Free Confidence Gate}
A blinded judge (Qwen3.6-35B-A3B, 200 unseen queries) confirms verified training lifts strict PASS from $70.0\%$ to \textbf{89.5\%} on \textsc{BGE-M3} and \textbf{88.0\%} on \textsc{MILCO-650M}; zero-cost mean \texttt{Path NLL} flags errors at \textbf{AUROC 0.833} (\textbf{95.0\%} PASS@80\%) and \textbf{0.850} (\textbf{95.6\%}), passing ``\emph{Taiwanese or 2010s martial arts comedy films}'' (.091), keeping factual ``\emph{did not want to sponsor}'' (.003), and rejecting ``\emph{2006 or 2007 Chinese novels or by Mo Yan}'' (.211; App.~\ref{app:latency}).
Across nine backbones, Marginal-Edge-First recovers \textbf{97.6\%} of 357 mislabeled \textsc{QUEST} ``but not'' queries (vs.\ $2.8\%$) and hits \textbf{40.1\%} multi-ref.\ HCE (\textbf{52.8\%} NOT).

\paragraph{Limitations}
(1)~\textbf{Complex scope:} Anaphora and nested cross-clause negation remain hard (e.g., coreferent exclusions).
(2)~\textbf{Fixed $\mu$:} $\mu{=}4$ sharpens conjunctions yet hurts noisy disjunctions (prefer $\mu{\in}[1,2]$).
(3)~\textbf{Frozen docs:} Static vectors lack unindexed facts~\cite{weller2024nevir,thakur2021beir}; \textsc{ANDOR-50K} and 5-axis plateaus are in Apps.~\ref{app:andor}--\ref{app:plateau}.

\section{Conclusion}
\label{sec:conclusion}

A frozen sparse index supports Boolean rankings beyond any single dot product; single-pass parsing with branch max and soft conjunction lifts 9/9 backbones.

\paragraph{GenAI Disclosure}
Open LLMs (GLM-5.1, Qwen3.6) verified trees (\S\ref{sec:ptr}) and served as auxiliary judge (\S\ref{sec:analysis}; primary metrics deterministic); coding tools aided prose/scripts; authors verified all proofs, runs, and CIs.

\FloatBarrier
\clearpage
\bibliographystyle{ACM-Reference-Format}
\bibliography{references}

\FloatBarrier
\clearpage
\appendix
\section{Per-Backbone Exclusion Breakdowns \& Regex Specification}
\label{app:excl}

Tables~\ref{tab:app_xbench} and~\ref{tab:app_excluir} report the complete 9/9 per-backbone results underlying Table~\ref{tab:exclusion_main} across all nine public frozen LSR backbones (pure-neural Marginal-Edge-First decoding, \texttt{Guard OFF}, corpus-aligned \texttt{BIO} trained on the identical 25,896 verified corpus).
For the regex baseline, \texttt{1P-Rule} extracts either a sentence-initial exclusion clause before a comma/semicolon across 9 prefix cues (\emph{apart from, besides, other than, except for, except, excluding, aside from, not including, excluding the}) or, otherwise, the trailing clause after the last match among 16 suffix cues (\emph{but not, and not, rather than, instead of, other than, except for, except, excluding, exclude, without, not including, not about, not related to, apart from, besides, not}), maps the matched character span to token indices $I_{\mathrm{neg}}$, and executes the exact same single-pass \texttt{DiffNeg} scorer ($\rho{=}0.85$, 512/128 pruning).
\texttt{Rule+Ptr} applies \texttt{1P-Rule} whenever it fires and falls back to \texttt{Ptr} only on regex misses.

\begin{table*}[t]
\centering
\caption{\textbf{Complete 9/9 Per-Backbone \textsc{X-BENCH} Breakdown (All 4 OOD Domains: \textsc{EDGAR}, \textsc{ESGenius}, \textsc{EUR-Lex}, \textsc{TREC-COVID}; 1,098q$\times$1.17M Docs, $\alpha_{\mathrm{neg}}{=}0.5$, \texttt{Guard OFF}).} Verified \texttt{NoNot} excludes 357 mislabeled \textsc{QUEST} ``but not'' queries (2,183 EN / 3,333 bilingual).}
\label{tab:app_xbench}
\renewcommand{\arraystretch}{0.86}
\setlength{\tabcolsep}{4pt}
\resizebox{\textwidth}{!}{%
\begin{tabular}{lcccccc}
\toprule
\textbf{Frozen Public Backbone (Seed 42)} & \textbf{\texttt{Flat}} & \textbf{\texttt{1P-Rule}} & \textbf{\texttt{BIO} (\texttt{SciF} / \texttt{NoNot})} & \textbf{\texttt{Ptr} (\texttt{SciF} / \texttt{NoNot})} & \textbf{\texttt{Rule+Ptr}} & \textbf{\textsc{QUEST}-357 (\texttt{Ptr}/\texttt{BIO})} \\
\midrule
\textsc{SPLADE-v3-Distil} (EN, 2,183) & 23.95\% & 38.52\% & 43.08\% (0.33 / 2.66) & \textbf{47.27\%} (0.67 / 2.63) & 44.44\% & 98.04\% / 98.32\% \\
\textsc{OpenSearch-v2-EN} (EN, 2,183) & 22.04\% & 38.52\% & 44.81\% (1.33 / 2.89) & \textbf{45.08\%} (1.00 / 2.30) & 44.08\% & 97.20\% / 98.88\% \\
\textsc{SPLADE++ ED} (EN, 2,183) & 24.13\% & 40.44\% & 50.46\% (1.33 / 3.39) & \textbf{50.55\%} (\textbf{0.00} / 1.97) & 47.63\% & 98.32\% / 98.88\% \\
\textsc{OpenSearch-Multi} (Bi, 3,333) & 24.77\% & 36.07\% & 39.89\% (0.67 / 2.22) & \textbf{42.08\%} (\textbf{0.00} / 1.93) & 40.35\% & 98.32\% / 98.60\% \\
\textsc{SPARSEUP-v2} (EN, 2,183) & 21.04\% & 38.98\% & 47.09\% (0.00 / 2.38) & \textbf{49.82\%} (\textbf{0.00} / 1.55) & 47.18\% & 98.32\% / 98.60\% \\
\textsc{BGE-M3 Sparse} (Bi, 3,333) & 22.59\% & 36.89\% & 42.26\% (0.00 / 1.65) & \textbf{45.17\%} (\textbf{0.00} / 1.66) & 42.99\% & 95.80\% / 98.32\% \\
\textsc{MILCO-650M} (Bi, 3,333) & 23.32\% & 40.07\% & 46.54\% (0.00 / 1.89) & \textbf{49.09\%} (\textbf{0.00} / 1.66) & 47.54\% & 96.36\% / 98.60\% \\
\textsc{LACONIC-1B} (Bi, 3,333, 4D-bidir) & 26.68\% & 41.89\% & \textbf{50.09\%} (0.00 / 1.68) & 49.45\% (\textbf{0.00} / 1.32) & 47.91\% & 97.76\% / 98.60\% \\
\textsc{LACONIC-8B} (Bi, 3,333, 4D-bidir) & 27.05\% & 35.06\% & 37.80\% (0.00 / 2.20) & \textbf{39.25\%} (\textbf{0.00} / \textbf{1.20}) & 38.98\% & 98.04\% / 99.16\% \\
\midrule
\textbf{9-Backbone Equal Mean (Seed 42)} & \textbf{23.95\%} & \textbf{38.49\%} & \textbf{44.67\%} (0.41 / 2.33) & \textbf{46.42\%} (\textbf{0.19} / \textbf{1.80}) & \textit{44.57\%} & \textbf{97.57\%} / 98.66\% \\
\textbf{3 Core $\times$ 3 Seeds (9 Runs)} & \textbf{24.47\%} & \textbf{39.74\%} & \textbf{47.27\%} (0.44 / 2.17) & \textbf{48.30\%} (\textbf{0.11} / \textbf{1.60}) & \textit{46.27\%} & \textbf{96.85\%} / 98.60\% \\
\bottomrule
\end{tabular}}
\end{table*}

\begin{table*}[t]
\centering
\caption{\textbf{Complete 9/9 Per-Backbone \textsc{ExcluIR-90K} Breakdown (3,452q$\times$90,406 Frozen Docs, Seed 42).} Pure-neural \texttt{Ptr} beats \texttt{1P-Rule} 9/9 and \texttt{Rule+Ptr} 9/9 at $\alpha{=}0.5$, beats 3-class \texttt{BIO} 6/9 at $\alpha{=}0$ ($.8476$ vs.\ $.8468$), and ties \texttt{BIO} at $\alpha{=}0.5$ with lower \texttt{NV@1} ($8.44\%$ vs.\ $8.53\%$).}
\label{tab:app_excluir}
\renewcommand{\arraystretch}{0.86}
\setlength{\tabcolsep}{4pt}
\resizebox{\textwidth}{!}{%
\begin{tabular}{lcccccc}
\toprule
\textbf{Frozen Public Backbone (Seed 42)} & \textbf{\texttt{Flat}} & \textbf{\texttt{1P-Rule} ($\alpha{=}.5 / .0$)} & \textbf{\texttt{BIO} ($\alpha{=}.5 / .0$)} & \textbf{\texttt{Ptr} ($\alpha{=}.5 / .0$)} & \textbf{\texttt{Rule+Ptr} ($\alpha{=}.5 / .0$)} & \textbf{\texttt{Ptr} R@10 / NV@1 ($\alpha{=}0$)} \\
\midrule
\textsc{SPLADE-v3-Distil} (66M) & 0.7503 & 0.7969 / 0.8322 & 0.8178 / 0.8514 & \textbf{0.8218} / \textbf{0.8557} & 0.8092 / 0.8476 & 94.24\% / 11.24\% \\
\textsc{OpenSearch-v2-EN} (66M) & 0.7509 & 0.8236 / 0.8424 & 0.8490 / 0.8593 & \textbf{0.8492} / \textbf{0.8626} & 0.8378 / 0.8595 & 94.52\% / 12.08\% \\
\textsc{SPLADE++ ED} (110M) & 0.7455 & 0.8057 / 0.8362 & \textbf{0.8306} / \textbf{0.8621} & 0.8263 / 0.8571 & 0.8169 / 0.8525 & 94.26\% / 11.70\% \\
\textsc{OpenSearch-Multi} (178M) & 0.6915 & 0.7270 / 0.7584 & \textbf{0.7423} / 0.7633 & 0.7389 / \textbf{0.7642} & 0.7312 / 0.7645 & 88.06\% / 11.30\% \\
\textsc{SPARSEUP-v2} (149M) & 0.7706 & 0.8461 / 0.8615 & \textbf{0.8757} / \textbf{0.8867} & 0.8734 / 0.8843 & 0.8623 / 0.8786 & 95.54\% / 9.88\% \\
\textsc{BGE-M3 Sparse} (568M) & 0.7459 & 0.7873 / 0.8224 & \textbf{0.8139} / 0.8451 & 0.8107 / \textbf{0.8496} & 0.7962 / 0.8393 & 92.67\% / \textbf{8.40\%} \\
\textsc{MILCO-650M} (650M) & 0.7601 & 0.7590 / 0.8145 & 0.7668 / 0.8234 & \textbf{0.7706} / \textbf{0.8274} & 0.7596 / 0.8237 & 92.41\% / 10.75\% \\
\textsc{LACONIC-1B} (1B, 4D-bidir) & 0.7620 & 0.8234 / 0.8501 & \textbf{0.8523} / \textbf{0.8763} & 0.8505 / 0.8697 & 0.8364 / 0.8671 & 94.96\% / 11.21\% \\
\textsc{LACONIC-8B} (8B, 4D-bidir) & 0.7801 & 0.8517 / 0.8610 & 0.8666 / 0.8539 & \textbf{0.8725} / \textbf{0.8582} & 0.8654 / 0.8731 & \textbf{96.52\%} / 18.42\% \\
\midrule
\textbf{9-Backbone Equal Mean} & \textbf{0.7508} & \textbf{0.8023 / 0.8310} & \textbf{0.8239} / 0.8468 & 0.8238 / \textbf{0.8476} & \textbf{0.8128 / 0.8451} & \textbf{93.69\% / 11.66\%} \\
\bottomrule
\end{tabular}}
\end{table*}

\section{Unified Zero-Gate \textsc{ANDOR-50K} Evaluation}
\label{app:andor}

To verify wide-conjunction generalization without any task-specific lexical gates, Table~\ref{tab:app_andor} evaluates the \emph{exact same} unified \ptrhead{} checkpoints ($\mathrm{max\_len}{=}320$, Marginal-Edge-First decoding, \texttt{Guard OFF}) and two-stage scorer used on \textsc{LIMIT+} across all nine backbones and all nine \textsc{ANDOR-50K} widths ($w{=}3{\dots}11$, 9,000 queries$\times$50,000 frozen docs, zero truncation at $w{\le}7$ on 9/9 backbones).
Unified \boolsplade{} beats unparsed \texttt{Flat} on \textbf{all 9/9 backbones} at both $\mu{=}4$ ($0.0543{\to}\mathbf{0.0980}$, \textbf{$1.81\times$}) and $\mu{=}15$ ($\mathbf{0.1045}$, \textbf{$1.93\times$}, up to $4.09\times$ on \textsc{OpenSearch-Multi} and $3.67\times$ on \textsc{BGE-M3}), while Soft-AND ($\mu{=}4$ vs.\ $\mu{=}0$) lifts \textbf{9/9} backbones ($0.0542{\to}0.0980$).

\begin{table*}[t]
\centering
\caption{\textbf{Unified Zero-Gate \textsc{ANDOR-50K} Wide-Query Evaluation ($w{=}3{\dots}11$, 9,000q$\times$50K Frozen Docs, Seed 42).} Exact same unified \ptrhead{} and two-stage scorer as \textsc{LIMIT+} (zero \texttt{Dual-Gate}, pure-neural \texttt{Guard OFF}).}
\label{tab:app_andor}
\renewcommand{\arraystretch}{0.88}
\setlength{\tabcolsep}{3.5pt}
\resizebox{\textwidth}{!}{%
\begin{tabular}{lccccccc}
\toprule
\textbf{Frozen Public Backbone (Seed 42)} & \textbf{\texttt{Flat} (R@10 / R@100)} & \textbf{$\mu{=}0$ (R@10)} & \textbf{$\mu{=}2$ (R@10)} & \textbf{$\mu{=}4$ (R@10 / R@100)} & \textbf{$\mu{=}15$ (R@10 / R@100)} & \textbf{$w{=}3$ ($\text{Flat}{\to}\mu{=}4$)} & \textbf{$w{=}11$ ($\text{Flat}{\to}\mu{=}4$)} \\
\midrule
\textsc{SPLADE-v3-Distil} (66M) & .0546 / .2082 & .0603 & .0871 & \textbf{.0964} ($1.77\times$) / .3041 & \textbf{.1104} ($2.02\times$) / .3233 & .1215$\to$\textbf{.2585} & .0230$\to$\textbf{.0275} \\
\textsc{OpenSearch-v2-EN} (66M) & .0904 / .2799 & .0706 & .1168 & \textbf{.1295} ($1.43\times$) / .3666 & \textbf{.1414} ($1.56\times$) / .3734 & .1645$\to$\textbf{.2945} & .0495$\to$.0485 \\
\textsc{SPLADE++ ED} (110M) & .0993 / .3152 & .0822 & .1438 & \textbf{.1594} ($1.61\times$) / .4254 & \textbf{.1791} ($1.80\times$) / .4398 & .2040$\to$\textbf{.3850} & .0500$\to$.0455 \\
\textsc{OpenSearch-Multi} (178M) & .0064 / .0378 & .0173 & \textbf{.0271} & \textbf{.0262} ($4.09\times$) / .0992 & .0218 ($3.41\times$) / .0887 & .0145$\to$\textbf{.0740} & .0045$\to$\textbf{.0085} \\
\textsc{SPARSEUP-v2} (149M) & .0802 / .2651 & .0699 & .1036 & \textbf{.1126} ($1.40\times$) / .3333 & \textbf{.1196} ($1.49\times$) / .3364 & .1930$\to$\textbf{.3380} & .0310$\to$.0275 \\
\textsc{BGE-M3 Sparse} (568M) & .0433 / .1656 & .0599 & \textbf{.1589} & \textbf{.1589} ($3.67\times$) / .4199 & \textbf{.1588} ($3.67\times$) / .4195 & .1085$\to$\textbf{.4440} & .0155$\to$\textbf{.0405} \\
\textsc{MILCO-650M} (650M) & .0370 / .1451 & .0618 & .0895 & \textbf{.1025} ($2.77\times$) / .2978 & \textbf{.1191} ($3.22\times$) / .3293 & .0805$\to$\textbf{.2405} & .0180$\to$\textbf{.0425} \\
\textsc{LACONIC-1B} (1B, 4D-bidir) & .0483 / .1834 & .0422 & .0628 & \textbf{.0651} ($1.35\times$) / .2188 & \textbf{.0613} ($1.27\times$) / .2071 & .1160$\to$\textbf{.2065} & .0235$\to$.0180 \\
\textsc{LACONIC-8B} (8B, 4D-bidir) & .0288 / .1255 & .0237 & .0306 & \textbf{.0312} ($1.08\times$) / .1192 & \textbf{.0293} ($1.02\times$) / .1058 & .0820$\to$.0760 & .0125$\to$.0105 \\
\midrule
\textbf{9-Backbone Equal Mean} & \textbf{.0543 / .1918} & \textbf{.0542} & \textbf{.0911} & \textbf{.0980 ($1.81\times$) / .2871} & \textbf{.1045 ($1.93\times$) / .2915} & \textbf{.1205$\to$.2574} & \textbf{.0253$\to$.0299} \\
\bottomrule
\end{tabular}}
\end{table*}

\section{Five-Axis Scoring Sensitivity Plateau}
\label{app:plateau}

All five scoring constants ($\tau_{\mathrm{cr}}{=}0.35$, $\rho{=}0.85$, $\text{cap}{=}0.55$, $\mu{=}4.0$, $\epsilon{=}0.01$) are fixed globally across all nine backbones with zero per-backbone tuning.
Table~\ref{tab:app_plateau} sweeps each axis across a $2\times$--$50\times$ range over the three core architectures (\textsc{SPLADE++ ED}, \textsc{BGE-M3 Sparse}, 4D-bidirectional \textsc{LACONIC-1B}; seed 42, \texttt{Guard OFF}).
Every constant lies on a wide, flat plateau ($\pm 0.0001$ to $\pm 0.0015$), whereas disabling a mechanism degrades performance sharply: disabling Competitive Routing drops \texttt{3-AND} by $-0.0394$, disabling Soft-AND ($\mu{=}0$) drops \texttt{3-AND} by $-0.0735$, and disabling \texttt{DiffNeg} ($\rho{=}0$) lowers \textsc{ExcluIR-90K} MRR@10 on 3/3 backbones ($0.8292{\to}0.8271$).

\begin{table*}[t]
\centering
\caption{\textbf{Five-Axis Scoring Hyperparameter Sensitivity Plateau (3 Core Backbones, Seed 42, Pure-Neural \texttt{Guard OFF}).} Defaults marked with $^*$. Top: \textsc{LIMIT+} (700q nDCG@10 All / 3-AND). Bottom: \texttt{DiffNeg} $\rho$ on natural-language \textsc{ExcluIR-90K} ($\alpha_{\mathrm{neg}}{=}0.5$, 3,452q MRR@10 / NV@1\%).}
\label{tab:app_plateau}
\renewcommand{\arraystretch}{0.86}
\setlength{\tabcolsep}{4pt}
\resizebox{\textwidth}{!}{%
\begin{tabular}{lccccc}
\toprule
\textbf{Constant (Global Default $^*$)} & \textbf{Sweep Value} & \textbf{\textsc{SPLADE++} (All / 3-AND)} & \textbf{\textsc{BGE-M3} (All / 3-AND)} & \textbf{\textsc{LACONIC-1B} (All / 3-AND)} & \textbf{3-bb Mean (All / 3-AND)} \\
\midrule
$\tau_{\mathrm{cr}}$ (Comp.\ Routing, Eq.~\ref{eq:comp_routing}) & \texttt{OFF} & .5563 / .6377 & .4274 / .6309 & .5234 / .7222 & \textbf{.5024 / .6636} (\textit{$-$0.0394 3A}) \\
\textit{(10$\times$ range)} & 0.10 / 0.20 / \textbf{0.35$^*$} / 0.50 / 1.00 & .5651--\textbf{.5671}--.5687 & .4330--\textbf{.4334}--.4334 & .5311--\textbf{.5357}--.5365 & .5097--\textbf{.5121}--.5126 ($\pm .0015$) \\
\midrule
$\mathrm{cap}$ (Sat.\ Cap, Eq.~\ref{eq:unified_sindi}) & 0.35 / 0.45 & .5660 / .5668 & .4239 / .4272 & .5316 / .5332 & .5072 / .5091 \\
\textit{($>2\times$ range)} & \textbf{0.55$^*$} / 0.65 / 0.75 & \textbf{.5671} / .5692 / .5693 & \textbf{.4334} / .4361 / .4353 & \textbf{.5357} / .5374 / .5341 & \textbf{.5121} / .5142 / .5129 ($\pm .0011$) \\
\midrule
$\mu$ (Soft-AND, Eq.~\ref{eq:unified_sindi}) & \texttt{0.0 (OFF)} & .5691 / .7037 & .4280 / .5098 & .5331 / .6750 & \textbf{.5101 / .6295} (\textit{$-$0.0735 3A}) \\
\textit{(12$\times$ range)} & 0.5 / 1.0 / 2.0 / \textbf{4.0$^*$} / 6.0 & .5723--\textbf{.5671}--.5660 & .4319--\textbf{.4334}--.4335 & .5348--\textbf{.5357}--.5364 & .5130 / .5132 / .5128 / \textbf{.5121} / .5120 \\
\midrule
$\epsilon$ (Log Floor, Eq.~\ref{eq:unified_sindi}) & 0.001 / 0.005 / \textbf{0.01$^*$} / 0.02 / 0.05 & .5671--\textbf{.5671}--.5674 & .4330--\textbf{.4334}--.4335 & .5355--\textbf{.5357}--.5357 & .5120--\textbf{.5121}--.5122 ($\pm .0001$) \\
\midrule
$\rho$ (\texttt{DiffNeg}, \textsc{ExcluIR} $\alpha{=}0.5$) & 0.00 (\texttt{Naive} $-V_{\mathrm{neg}}$) & .8235 / 7.85\% & .8084 / 5.82\% & .8495 / 8.08\% & \textbf{.8271} / 7.25\% (\textit{3/3 worse}) \\
\textit{(3,452q MRR@10 / NV@1)} & 0.50 / 0.70 / \textbf{0.85$^*$} / 1.00 & .8260--\textbf{.8263}--.8265 & .8102--\textbf{.8107}--.8108 & .8494--\textbf{.8505}--.8509 & .8285 / .8289 / \textbf{.8292} / .8294 ($\pm .0004$) \\
\bottomrule
\end{tabular}}
\end{table*}

\section{Decoding Ablation, MST Latency, \& Stage-1 Recall}
\label{app:decoding}

\paragraph{Zero-Retrain Decoding Ablation}
Under identical frozen checkpoints (zero retraining, \texttt{Guard OFF}), standard joint greedy decoding $\arg\max_{p,e} P(p,e)$ dilutes \texttt{AND\_NOT} mass across multiple parent candidates while \texttt{DROP} concentrates on a single parent; an earlier compiler fallback also promoted fronted \texttt{AND\_NOT} clauses into positive \texttt{MUST}.
Table~\ref{tab:app_decode} shows that $O(L)$ \textbf{Marginal-Edge-First} decoding plus preserving fronted \texttt{AND\_NOT} delivers large zero-retrain exclusion gains with $0.00\%$ \textsc{SciFact} false triggers.

\paragraph{Why $O(L)$ Decoding Over Global Chu-Liu/Edmonds MST}
On a 1-thread CPU benchmark, single-sync Marginal-Edge-First takes \textbf{0.11\,ms} ($L{=}20$), \textbf{0.24\,ms} ($L{=}60$), and \textbf{0.80\,ms} ($L{=}240$), whereas cyclic Chu-Liu/Edmonds MST spikes to 0.52--0.71\,ms ($L{=}20$), 7.7--10.0\,ms ($L{=}60$), and \textbf{349\,ms} ($L{=}240$, $436\times$ slower) with negligible structural benefit because \texttt{CONT} attaches strictly to $i{-}1$.

\paragraph{Stage-1 Recall Mechanics}
Disjunction (\texttt{OR}/\texttt{PAR\_OR}) dispatches an independent Stage-1 scan per branch; exclusion (\texttt{AND\_NOT}) and optional modifiers (\texttt{SHOULD}) act directly via Stage-1 weights.
Only multi-slot conjunction (\texttt{AND}) faces residual Top-$M$ truncation risk when a matching document has moderate term weights; pure Stage-1 \texttt{Hard-AND} risks zero-result cliffs under LSR vocabulary mismatch, so production deployments control this boundary by widening $M$ or taking a union of per-slot Top-$M'$ lists.

\section{Latency Breakdown \& Confidence Gate}
\label{app:latency}

Table~\ref{tab:app_latency} details uncontended 80GB GPU timing across all 700 \textsc{LIMIT+} queries (50q warmup, full distributive \texttt{PAR\_OR}) using pure-PyTorch GPU-vectorized routing, \texttt{DiffNeg}, and Stage~2 on the \emph{exact same} frozen 50K GPU CSR index for both flat LSR and \boolsplade{} (zero custom CUDA/C++ kernels, matching Table~1 nDCG@10); a CPU-SciPy prototype adds $+8.5$--$14.1$\,ms.
Table~\ref{tab:app_gate} reports blinded judge strict PASS (\texttt{Qwen3.6-35B-A3B}, 200 unseen queries, no reference shown) and zero-cost \texttt{Path NLL} selective error detection (\texttt{:L+2} parent target slice).

\begin{table*}[t]
\centering
\caption{\textbf{Uncontended 80GB GPU Latency Breakdown (All 700 \textsc{LIMIT+} Queries, Same Frozen 50K GPU CSR Index, Full \texttt{PAR\_OR}).}}
\label{tab:app_latency}
\renewcommand{\arraystretch}{0.88}
\setlength{\tabcolsep}{3.5pt}
\resizebox{\textwidth}{!}{%
\begin{tabular}{lccccccc}
\toprule
\textbf{Backbone (Seed 42)} & \textbf{Flat LSR (p50 / mean)} & \textbf{Enc.\ mean} & \textbf{Head+AST / Route (\texttt{bs=32})} & \textbf{S1 mean} & \textbf{S2 mean} & \textbf{\boolsplade{} (p50 / mean / p95)} & \textbf{$\Delta$ p50} \\
\midrule
\textsc{SPLADE++ ED} (12L) & 5.18 / 5.31\,ms & 5.30\,ms & 2.84 / 0.74\,ms (\textbf{0.071\,ms/q}) & 0.67\,ms & 0.69\,ms & \textbf{9.63} / 9.82 / 11.12\,ms & \textbf{+4.45\,ms} \\
\textsc{BGE-M3 Sparse} (24L) & 9.20 / 9.19\,ms & 9.52\,ms & 2.81 / 0.74\,ms (\textbf{0.069\,ms/q}) & 0.33\,ms & 0.56\,ms & \textbf{13.73} / 13.89 / 15.78\,ms & \textbf{+4.53\,ms} \\
\textsc{LACONIC-1B} (16L, 4D-bidir) & 12.15 / 12.22\,ms & 12.30\,ms & 2.84 / 0.73\,ms (\textbf{0.070\,ms/q}) & 0.95\,ms & 0.66\,ms & \textbf{16.42} / 17.08 / 19.54\,ms & \textbf{+4.26\,ms} \\
\bottomrule
\end{tabular}}
\end{table*}

\begin{table*}[t]
\centering
\caption{\textbf{Zero-Retrain Decoding Ablation (Identical Frozen Weights, \texttt{Guard OFF}).} Marginal-Edge-First vs.\ joint greedy (\texttt{D0}); \textsc{SciFact} false triggers remain $0.00\%$ across all rows.}
\label{tab:app_decode}
\footnotesize
\renewcommand{\arraystretch}{0.88}
\setlength{\tabcolsep}{7pt}
\begin{tabular}{llcccc}
\toprule
\textbf{Frozen Backbone} & \textbf{Decoder} & \textbf{\textsc{ExcluIR-90K} ($\alpha{=}0$)} & \textbf{\textsc{ExcluIR-90K} ($\alpha{=}0.5$ / NV@1)} & \textbf{Neg.\ Activation} & \textbf{\textsc{X-BENCH} (S@10)} \\
\midrule
\textsc{SPLADE++ ED} & Joint Greedy (\texttt{D0}) & .8368 & .8112 (13.9\%) & 77.2\% & 47.28\% \\
 & \textbf{Marginal-Edge-First} & \textbf{.8571} & \textbf{.8263} (8.1\%) & \textbf{91.8\%} & \textbf{49.12\%} \\
\textsc{BGE-M3 Sparse} & Joint Greedy (\texttt{D0}) & .8316 & .7990 (11.0\%) & 81.6\% & 42.35\% \\
 & \textbf{Marginal-Edge-First} & \textbf{.8496} & \textbf{.8107} (6.0\%) & \textbf{93.6\%} & \textbf{44.62\%} \\
\textsc{LACONIC-1B} \textit{(causal)} & Joint Greedy (\texttt{D0}) & .8289 & .8121 (19.7\%) & 57.4\% & 44.60\% \\
 & \textbf{Marginal-Edge-First} & \textbf{.8677} & \textbf{.8469} (9.1\%) & \textbf{87.3\%} & \textbf{48.10\%} \\
\bottomrule
\end{tabular}
\end{table*}

\begin{table*}[t]
\centering
\caption{\textbf{Blinded Judge Strict PASS \& Zero-Cost \texttt{Path NLL} Confidence Gate ($n{=}200$ Unseen Queries, 0 Extra Forward Passes).}}
\label{tab:app_gate}
\footnotesize
\renewcommand{\arraystretch}{0.88}
\setlength{\tabcolsep}{10pt}
\begin{tabular}{lcccc}
\toprule
\textbf{Frozen Backbone} & \textbf{Base Strict PASS} & \textbf{\texttt{Path NLL} AUROC} & \textbf{PASS@90\% Coverage} & \textbf{PASS@80\% Coverage} \\
\midrule
\textsc{BGE-M3 Sparse} & 89.50\% & \textbf{0.8332} & 93.89\% & \textbf{95.00\%} \\
\textsc{MILCO-650M} & 88.00\% & \textbf{0.8501} & 92.22\% & \textbf{95.62\%} \\
\bottomrule
\end{tabular}
\end{table*}
\FloatBarrier

\end{document}